%% file: main.tex
\documentclass[a4paper, 10pt, twocolumn]{article} 
\input{gamma26-template}

\usepackage{tikz}
\usepackage{graphicx}

\title{
    Probing ultra-heavy dark matter \\ with PANOSETI:
    Prospects for\\ dwarf spheroidal searches}

\author{
	\authorstyle{
    S.~Ravikularaman\textsuperscript{\color{GammaDarkGreen}1},
    A.~Brown\textsuperscript{\color{GammaDarkGreen}2},
    S.~Fegan\textsuperscript{\color{GammaDarkGreen}3},
    L.~Fiedler\textsuperscript{\color{GammaDarkGreen}1},
    B.~Godfrey\textsuperscript{\color{GammaDarkGreen}4},
    J.~Holder\textsuperscript{\color{GammaDarkGreen}5},
    P.~Horowitz\textsuperscript{\color{GammaDarkGreen}6},
    A.W.~Howard\textsuperscript{\color{GammaDarkGreen}7},
    A.~Johnson\textsuperscript{\color{GammaDarkGreen}2},
    N.~Korzoun\textsuperscript{\color{GammaDarkGreen}1}
    W.~Liu\textsuperscript{\color{GammaDarkGreen}4},
    J.~Maire\textsuperscript{\color{GammaDarkGreen}2},
    Y.~Popovych\textsuperscript{\color{GammaDarkGreen}1},
    E.~Pueschel\textsuperscript{\color{GammaDarkGreen}1},
    N.~Rault-Wang\textsuperscript{\color{GammaDarkGreen}4},
    D.~Werthimer\textsuperscript{\color{GammaDarkGreen}4},
    S.A.~Wright\textsuperscript{\color{GammaDarkGreen}2}
    }
	\newline\newline
	{\footnotesize
        \textsuperscript{\color{GammaDarkGreen}1}\institution{Astronomisches Institut, Ruhr-Universität Bochum, Universitätsstr. 150, Bochum, 44801, Germany}\\
        \textsuperscript{\color{GammaDarkGreen}2}\institution{Department of Astronomy \& Astrophysics, University of California San Diego, 9500 Gilman Dr, La Jolla, 92093, USA}\\
        \textsuperscript{\color{GammaDarkGreen}3}\institution{Laboratoire Leprince-Ringuet, CNRS/IN2P3, École Polytechnique, Institut Polytechnique de Paris, Palaiseau, 91120, France}\\
        \textsuperscript{\color{GammaDarkGreen}4}\institution{Department of Astronomy, University of California Berkeley, 501 Campbell Hall, Berkeley, 94720, USA}\\
        \textsuperscript{\color{GammaDarkGreen}5}\institution{Department of Physics and Astronomy and the Bartol Research Institute, University of Delaware, 104 The Green, Newark, 19716, USA}\\
        \textsuperscript{\color{GammaDarkGreen}6}\institution{Department of Physics, Harvard University, 17 Oxford St, Cambridge, 02138, USA}\\
        \textsuperscript{\color{GammaDarkGreen}7}\institution{Department of Astronomy, California Institute of Technology, 1200 E. California Blvd., Pasadena, 91125, USA}
    }\\
}

\date{\today}
\newcommand{\website}{\href{https://plan.events.mpg.de/event/543/}{Proceedings of the 9th Heidelberg Gamma-Ray Symposium}} 

\begin{document}
\sansmath\maketitle
\thispagestyle{fancy}

\lettrineabstract{Ultra-heavy dark matter, with masses above 100 TeV, remains an under-explored region of parameter space in indirect dark matter searches. Self-annihilation or decay of these particles may produce very-high-energy gamma rays, motivating observations with instruments optimized at the highest energies. \\
The Dark100 project will consist of an array of 7 telescopes, out of which 4 are currently deployed, using the Panoramic Search for Extraterrestrial Intelligence (PANOSETI) telescope system. It will operate as an imaging atmospheric Cherenkov telescope array, designed to probe gamma rays from tens of TeV up to the PeV scale.\\
We aim to evaluate the sensitivity of the Dark100 array to gamma-ray signals from UHDM annihilation in dwarf spheroidal galaxies, which are among the most promising targets due to their high dark matter content and low astrophysical backgrounds. The expected gamma-ray flux from dark matter annihilation is modeled using benchmark particle physics scenarios and astrophysical J-factors adopted from literature for the selected dwarf spheroidal galaxy. The Dark100 array’s instrument response is derived from air-shower simulations and a preliminary instrument model.\\
We present the first estimates of the Dark100 array’s sensitivity to dark matter annihilation signals in the ultra-heavy mass regime.}

\section{Introduction}

\subsection{Ultra-heavy dark matter}

For almost a century, evidence for the existence of dark matter (DM) has been accumulating through observations of galaxy clusters, galaxy rotation curves, and the cosmic microwave background, to name the most prominent examples. Although today we know that it makes up over 85\% of the matter in the Universe, the nature of DM remains unknown. Numerous particle physics scenarios and candidate particles have been proposed to explain its nature. However, despite extensive searches across a wide range of masses, no conclusive evidence for a DM particle has been found, motivating interest in heavier DM candidates. While unitarity places an upper bound of around 100 TeV on the mass of point-like thermal relic particles, as larger masses would result in annihilation cross-sections too small to account for the observed DM abundance in the present-day Universe, the existence of composite DM candidates with geometric cross-sections cannot be ruled out. These particles, known as ultra-heavy dark matter (UHDM), could span a mass range from the electroweak scale $\sim$ 100 TeV up to the Planck mass $\sim$ $10^{16}$ TeV \cite{tak22}.

UHDM could produce gamma-ray emission through both annihilation and decay. Although decay signals are expected to be strongest in galaxy clusters, the large distances to these targets make the resulting flux relatively weak compared to that expected from annihilation. Therefore, this study focuses on annihilation signals. Dwarf spheroidal galaxies (dSphs) are particularly interesting targets because of their very high mass-to-light ratios, making them some of the most dark-matter-dominated objects known. Furthermore, their low levels of astrophysical gamma-ray emission make them promising targets for indirect DM searches.

Given the high mass range of UHDM, the resulting gamma rays are also expected to lie in the TeV-PeV energy range. This energy range is beyond the reach of current imaging atmospheric Cherenkov telescopes, requiring an experiment that combines sensitivity to very-high-energy gamma rays with a large effective area, while being cost-effective. The Dark100 telescope array is particularly well suited to exploring this largely uncharted parameter space.

\subsection{PANOSETI and the Dark100 array}

\begin{figure}
\centering
\includegraphics[width=\columnwidth]{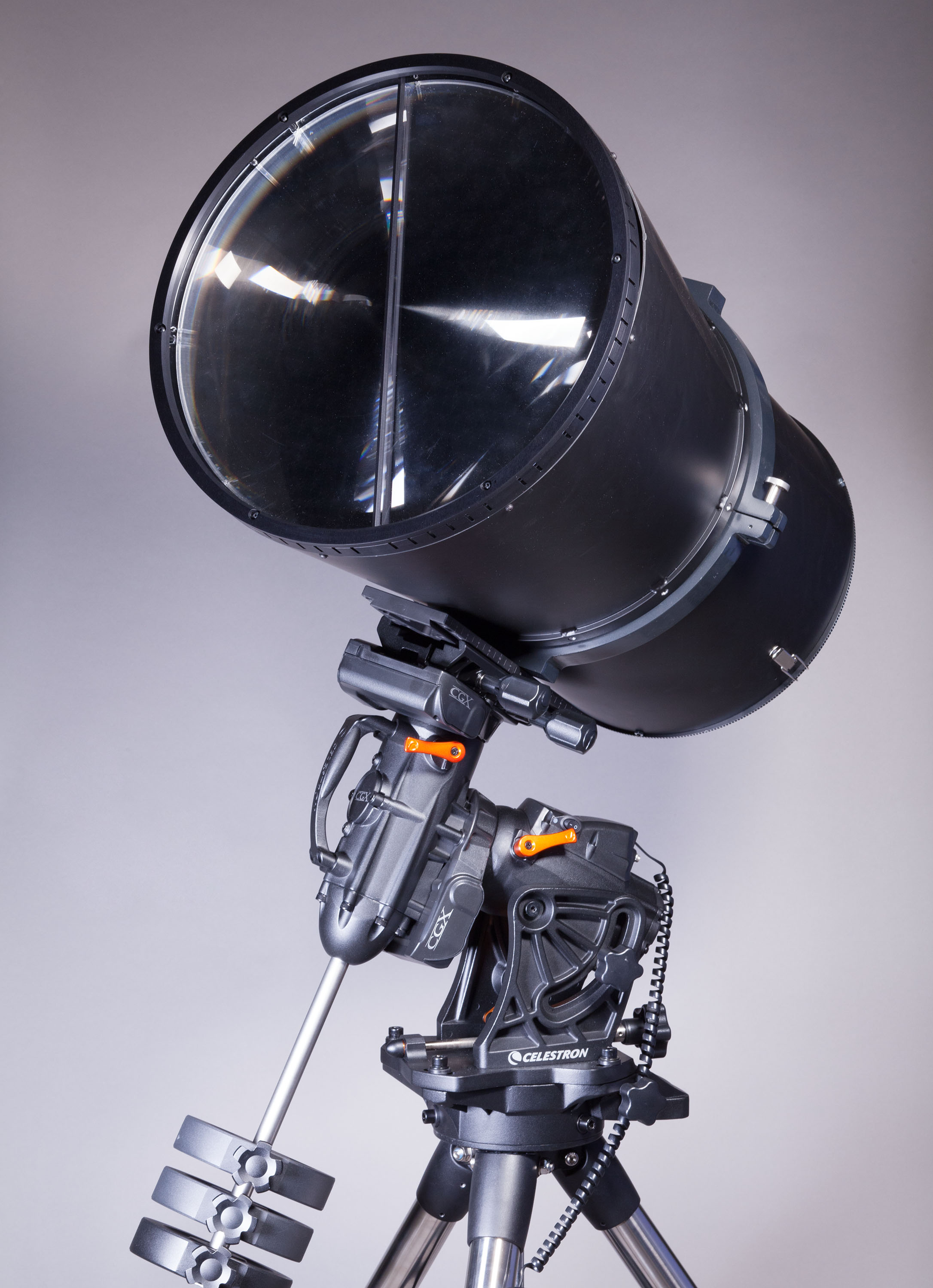}
\caption{Prototype of the PANOSETI telescope. The telescope is placed inside a dome at each site.}
\label{fig:myFigure}
\end{figure}

The Panoramic Search for Extraterrestrial Intelligence (PANOSETI) telescopes were initially designed to detect optical technosignatures (signals that could indicate the presence of intelligent life beyond Earth) and other transient astrophysical phenomena. They are therefore designed to detect nanosecond-scale optical pulses, making them also suitable for detecting Cherenkov emission from cosmic rays and gamma rays.

Each telescope is equipped with a camera consisting of four quadrant boards. Each quadrant board comprises a \(16\times16\) array of square silicon photomultiplier (SiPM) pixels, each covering a solid angle of \(0.31^\circ\times0.31^\circ\). This gives a total of 1024 pixels per camera, providing a large square field of view of approximately \(10^\circ\times10^\circ\). Rather than using a mirror, the incoming light is focused onto the camera by a Fresnel lens with a diameter of 0.46 m. Further technical details about the experiment can be found in \cite{mai22, mai26, joh26}.

The Dark100 array, located at Palomar Observatory (33.3564°N, 116.865°W, 1706 m a.s.l.), will comprise seven PANOSETI telescopes, when complete. Currently, four of the seven telescopes are operational. As of December 2026, more than 250 hours of data have been recorded, over half of which were collected on the Crab Nebula. Preliminary results from these observations, along with details of the calibration procedures, can be found in \cite{kor26, pop26}. While the array is still undergoing commissioning, we are also exploring its potential for additional science goals, particularly the search for DM.

In the following, we present the results of a first study of the sensitivity of the complete seven-telescope Dark100 array to DM annihilation signals from the Ursa Major II dSph. The predicted gamma-ray signal from this target is convolved with the instrument response functions of the seven-telescope array. We then determine the velocity-averaged annihilation cross-section, \(\langle\sigma v\rangle\), required for a \(5\sigma\) detection using an ON/OFF analysis.

\begin{figure}
\centering
\includegraphics[trim=7cm 6cm 7cm 4.5cm, clip, width=\columnwidth]{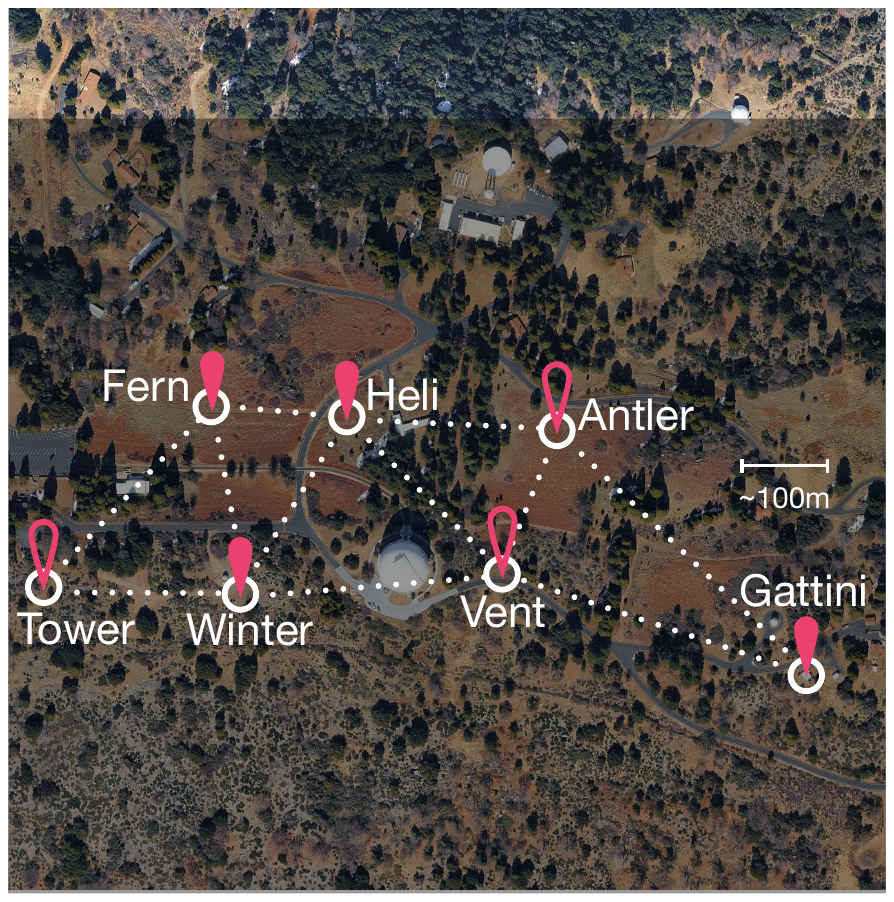}
\caption{The map of the full Dark100 array at Palomar Observatory. The filled points show the four currently operational sites. The empty points are planned for 2027.}
\label{fig:myFigure}
\end{figure}

\section{Methods}

Our aim is to determine the velocity-averaged annihilation cross-sections that can be probed with the complete Dark100 array. To this end, we calculate the DM signal strength required to achieve a 5$\sigma$ detection significance using an ON/OFF analysis.

The predicted signal from a DM target is given in \cite{ach24}:
\begin{equation}
    S = \frac{\langle\sigma{v}\rangle}{8\pi{M_\chi}^2}\int_{E_t}\int_{E_r}\,dE_r\,dE_t\frac{dN_\gamma}{dE_t}(E_t)J(E_t)A_{eff}(E_t)D(E_t\vert E_r)
\end{equation} where $\langle\sigma{v}\rangle$ is the velocity-averaged annihilation cross-section,  $M_\chi$ is the mass of the DM particle, $E_t$ and $E_r$ are respectively the true and reconstructed energies of the gamma rays, $dN_\gamma/dE_t$ is the annihilation photon spectrum predicted by the underlying particle physics model, $J(E_t)$ is the astrophysical J-factor convolved with the point-spread function (PSF) of the instrument, $A_{eff}$ is the effective area of the instrument and $D(E_t\vert E_r)$ is the energy dispersion in reconstruction. 

The expected number of counts in the ON region consists of the predicted DM signal plus the expected background contribution, while the OFF region contains only background events. We use the Li \& Ma significance to quantify the statistical significance of the signal above the background \cite{lim83}:

\begin{equation}
    S = \sqrt{-2\ln{\lambda}}
\end{equation} where

\begin{equation}
    \lambda = \left[\frac{\alpha}{1+\alpha}\left(\frac{N_{on}+N_{off}}{N_{on}}\right)\right]^{N_{on}}\left[\frac{1}{1+\alpha}\left(\frac{N_{on}+N_{off}}{N_{off}}\right)\right]^{N_{off}}
\end{equation}

where $N_{\mathrm{on}}$ and $N_{\mathrm{off}}$ denote the number of counts in the ON and OFF regions, respectively, and $\alpha$ is the ratio of the ON-region area to the combined area of the OFF regions. We then determine the minimum velocity-averaged annihilation cross-section required to achieve a 5$\sigma$ detection.

\subsection{Particle physics}

\begin{figure}[h]
    \centering
    \begin{tikzpicture}
        \node[inner sep=0] (fig) {
            \includegraphics[width=\columnwidth]{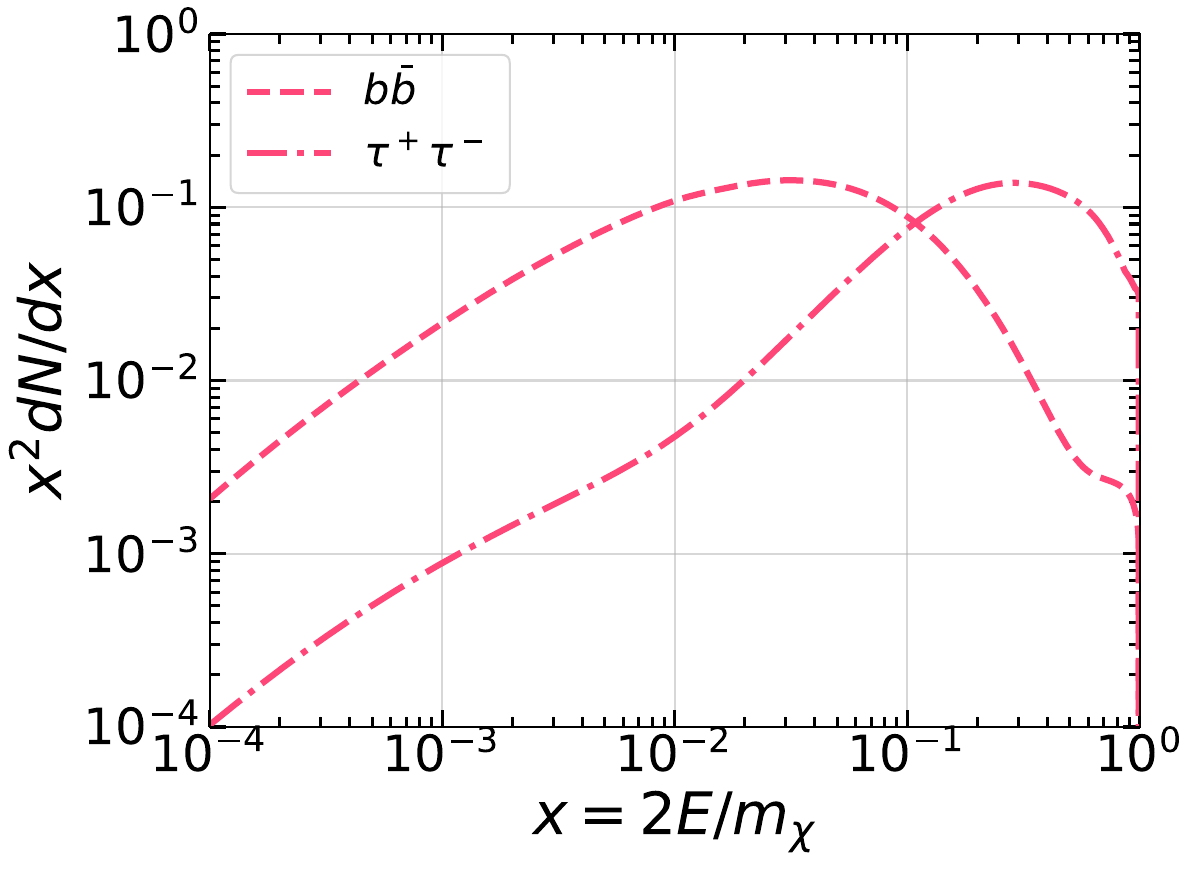}
        };
        \node[rotate=0, text=gray, opacity=0.35]
        at ([xshift=0.5cm,yshift=0cm]fig.center) {
            \bfseries\huge Preliminary $\gamma$26
        };
    \end{tikzpicture}
    \caption{Photon spectra predicted by HDMSpectra from the annihilation of a DM particle of mass 100 TeV assuming a 100\% branching ratio into each of the two channels: $b\bar{b}$ and the $\tau^+\tau^-$.}
    \label{ann}
\end{figure}

The $dN_\gamma/dE$ term describes the particle physics contribution to the predicted gamma-ray spectrum. Since we focus on UHDM, we use HDMSpectra \cite{bau21} to calculate the photon spectra in the DM mass range of interest for Dark100, i.e. from 10 TeV to 100 PeV. We consider annihilation only and investigate two annihilation channels, $b\bar{b}$ and $\tau^+\tau^-$, each assuming a 100\% branching fraction. As an example, Fig.~\ref{ann} shows the resulting photon spectra for a 100 TeV DM particle for both channels.

\subsection{Astrophysics}

Dwarf spheroidal galaxies are particularly well suited for indirect DM searches through annihilation. Given the location of the Dark100 array, observations of the Northern sky are favoured. In this first study, we focus on Ursa Major II, a dSph located approximately 30 kpc from the Solar System. With a mass-to-light ratio of around 2000 $M_\odot/L_\odot$, it is among the most interesting targets for indirect DM detection.

We assume a Navarro-Frenk-White density profile: 
\begin{equation}
    \rho(r) = \frac{\rho_s}{(r/r_s)(1 + (r/r_s))^2} 
\end{equation}
when $r<r_t$ and 0 otherwise. We adopt the density profile parameters from \cite{ach24}: $\rho_s=4.9\times10^{-2}~\rm{M}_\odot\cdot\rm{pc}^3$, $r_s=7.5\times10^2~\rm{pc}$, $r_t=8.1\times10^3~\rm{pc}$.

We can now calculate the J-factor, which characterises the expected DM annihilation signal from an astrophysical target. The differential J-factor, also referred to as the J-profile, describes the angular distribution of the annihilation signal:

\begin{equation}
    \frac{dJ}{d\Omega} = \int_{\rm los} \rho^2(l, \Omega)\,dl
\end{equation}.

Integrating the J-profile over a solid angle corresponding to the typical angular $\theta$-cut applied in gamma-ray analyses yields the J-factor within the selected signal region:
\begin{equation}
    J(\theta_{max}) = 2\pi\int_{0}^{\theta_{max}}\frac{dJ}{d\Omega}\sin{\theta}\,d\theta
\end{equation}

\subsection{Instrument}

Once the predicted photon spectra and the astrophysical target have been defined, we can assess the sensitivity of the instrument to the expected DM signal. This requires the instrument response functions (IRFs) of the Dark100 array, namely the PSF, the energy dispersion, and the effective area.

\begin{figure}
    \centering
    \begin{tikzpicture}
        \node[inner sep=0] (fig) {
            \includegraphics[width=\columnwidth]{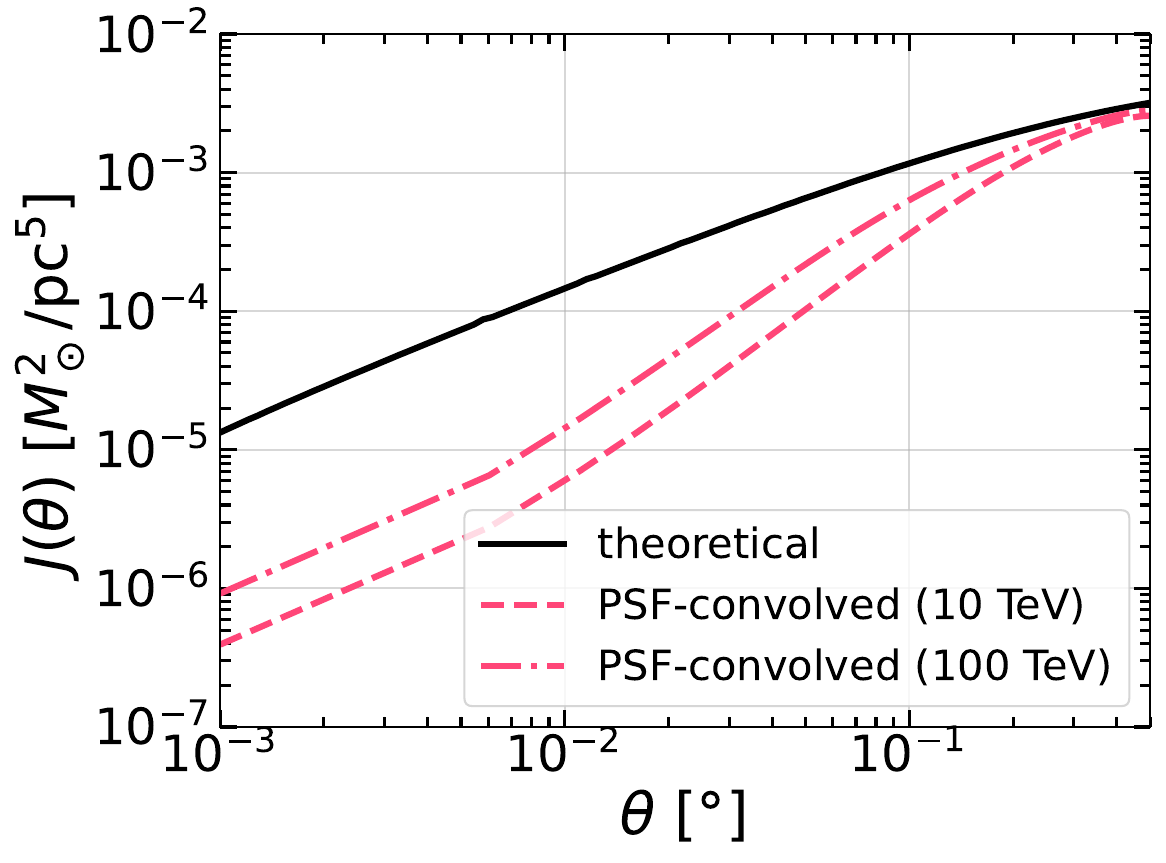}
        };
        \node[rotate=0, text=gray, opacity=0.35]
        at ([xshift=0.5cm,yshift=0.1cm]fig.center) {
            \bfseries\huge Preliminary $\gamma$26
        };
    \end{tikzpicture}
    \caption{The J-factor as a function of the angular distance between the centre of the target and the line of sight. The black curve shows the theoretical prediction for Ursa Major II, based on density profile parameters from \cite{ach24}. The two red curves show the result of the convolution of the J-factor with the Dark100 PSF at 10 and 100 TeV.}
    \label{jth}
\end{figure}

Based on CORSIKA simulations of extensive air showers, we obtain preliminary estimates of the PSF as a function of energy and angular distance from the source. We account for the finite angular resolution of the instrument by convolving the J-profile with the PSF at each energy. Assuming radial symmetry, this convolution is performed using a Hankel transform, yielding the energy-dependent, PSF-convolved J-factor $J(E)$. Fig.~\ref{jth} shows the theoretical J-factor for Ursa-Major II and the results of the convolution with Dark100's PSF at 10 and 100 TeV.

Initial simulations and energy reconstruction using a \texttt{GradientBoostingRegressor} from scikit-learn yield an energy resolution of approximately 10\%. Based on this preliminary result, and as a first approximation for the present sensitivity study, we neglect energy dispersion. This assumption will be revisited as the instrument response functions are further refined.

The effective area is calculated from simulations of air showers initiated within a \(1.6\,\mathrm{km}\times1.6\,\mathrm{km}\) region, considering only events that trigger at least two telescopes. For the complete seven-telescope array, we obtain an effective area of approximately \(0.1\,\mathrm{km}^2\) at 10 TeV, which is of the same order of magnitude as that of VERITAS. The effective area increases with energy, reaching approximately \(0.5\,\mathrm{km}^2\) at 500 TeV.

\subsection{Background}

For the estimation of the OFF counts, we use real Crab Nebula observations taken in January 2026. However, these data were collected with a three-telescope configuration and are therefore expected to provide a conservative (i.e. overestimated) background estimate, as improved gamma/hadron separation is anticipated for the larger array. Following energy and shower-core reconstruction, we select only events reconstructed within the OFF regions. These consist of 12 circular regions, each located at an angular distance of \(0.8^\circ\) from the ON region, which is defined as a circle with a radius of \(0.2^\circ\). The ratio of the ON-region area to the combined area of the 12 OFF regions is therefore \(\alpha = 1/12\).

\section{Results}

\begin{figure}
    \centering
    \begin{tikzpicture}
        \node[inner sep=0] (fig) {
            \includegraphics[width=\columnwidth]{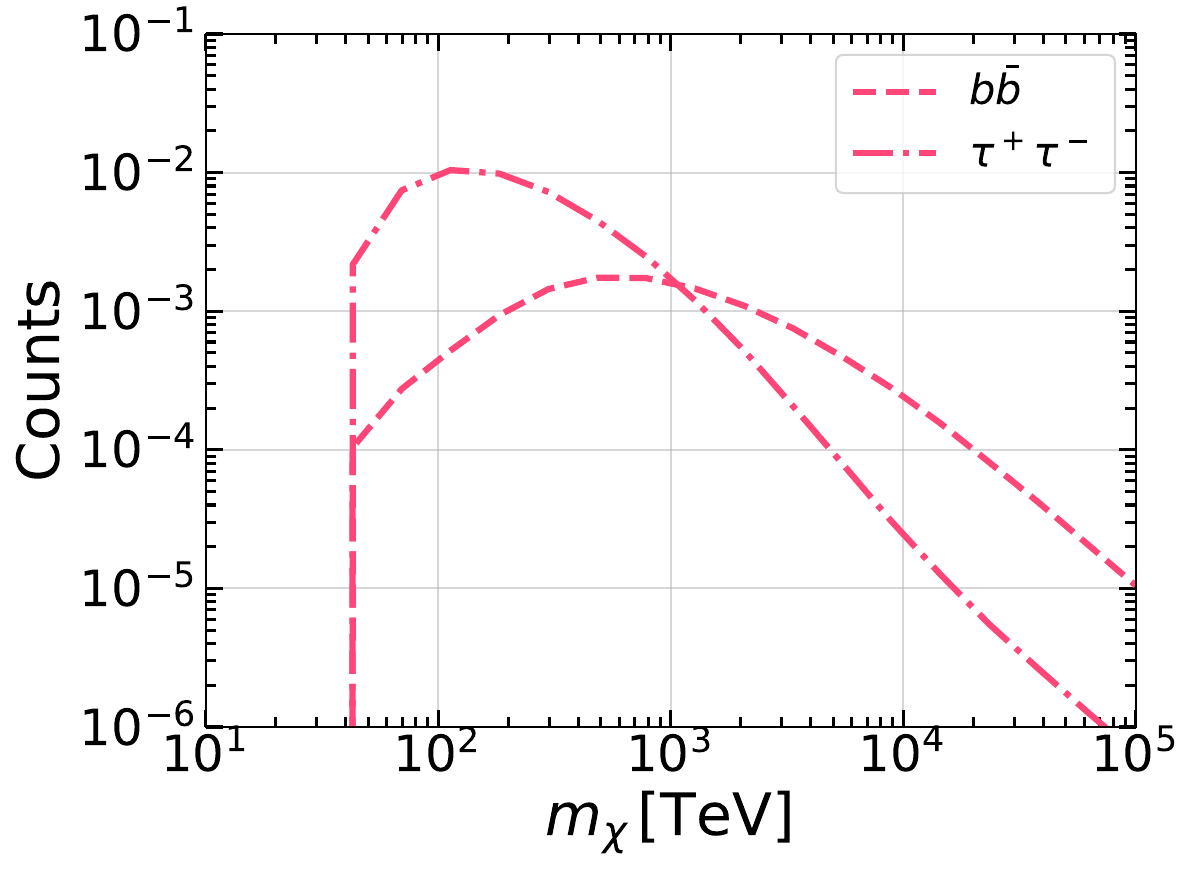}
        };
        \node[rotate=0, text=gray, opacity=0.35]
        at ([xshift=0.5cm,yshift=0.1cm]fig.center) {
            \bfseries\huge Preliminary $\gamma$26
        };
    \end{tikzpicture}
    \caption{Predicted gamma-ray counts as a function of the mass of the annihilating DM particle through the $b\bar{b}$ and the $\tau^+\tau^-$ channels.}
    \label{counts}
\end{figure}

We consider DM particle masses ranging from 10 TeV to 100 PeV. Fig.~\ref{counts} shows the predicted number of gamma-ray counts from Ursa Major II for each of the two annihilation channels considered, assuming an observation time of 50 hours and a reference velocity-averaged annihilation cross-section of $\langle\sigma v\rangle_{\mathrm{ref}}=10^{-23}\,\mathrm{cm^3\,s^{-1}}$.

\begin{figure*}
    \centering
    \begin{tikzpicture}
        \node[inner sep=0] (fig) {
            \includegraphics[width=\textwidth]{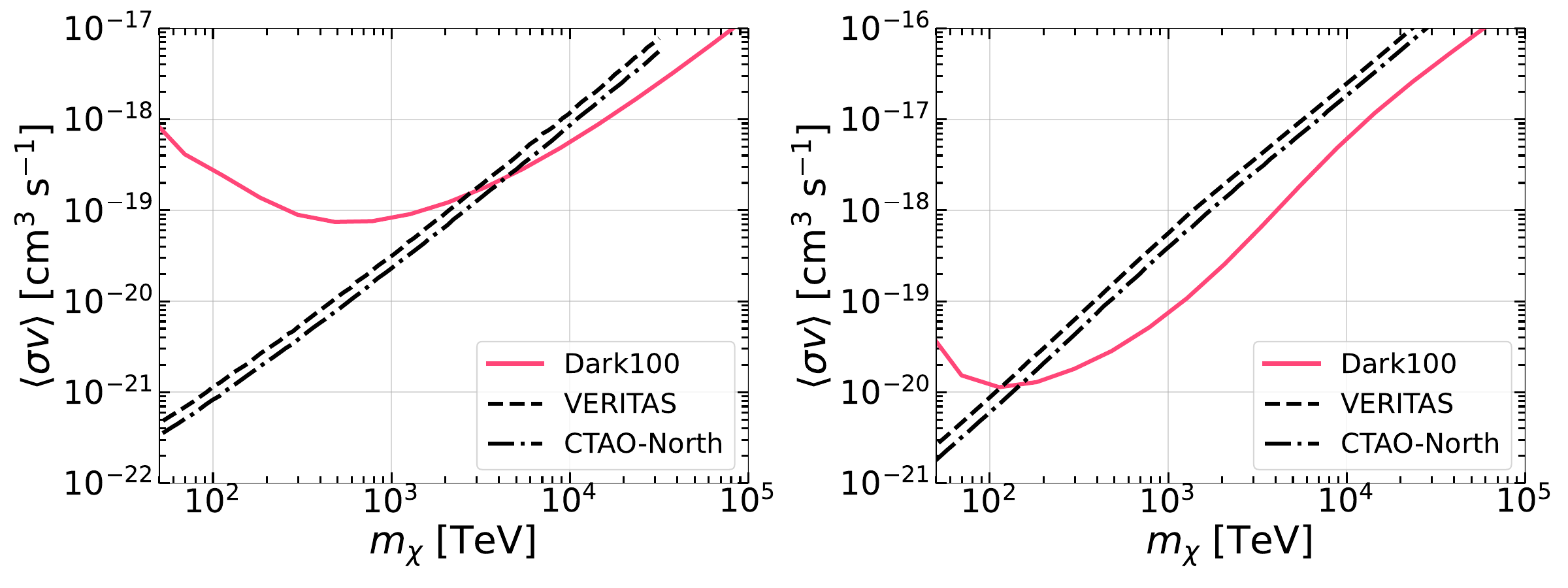}
        };
        \node[rotate=0, text=gray, opacity=0.35]
        at ([xshift=-3.5cm,yshift=0.1cm]fig.center) {
            \bfseries\huge Preliminary $\gamma$26
        };
        \node[rotate=0, text=gray, opacity=0.35]
        at ([xshift=5cm,yshift=0.1cm]fig.center) {
            \bfseries\huge Preliminary $\gamma$26
        };
    \end{tikzpicture}
    \caption{Dark100's sensitivity to DM signals from Ursa Major II compared to that of VERITAS and CTAO-North for a similar dSph \cite{tak22}. The required velocity-weighted annihilation cross-section for a $5\sigma$ detection as a function of the DM mass. The left plot shows the annhilation through the $b\bar{b}$ channel and the right plot, through the $\tau^+\tau^-$ channel.}
    \label{sigv}
\end{figure*}

We use the predicted signal and background counts in the ON and OFF regions to calculate the Li \& Ma significance \cite{lim83}. Since the signal counts scale linearly with the annihilation cross-section, we numerically solve for the cross-section that yields a 5$\sigma$ significance. This is achieved using Brent's root-finding method \texttt{brentq}, which determines the cross-section for which the difference between the calculated significance and the 5$\sigma$ threshold vanishes. The velocity-averaged annihilation cross-section required for each DM mass to achieve a 5$\sigma$ detection significance above the background is shown in Fig.~\ref{sigv}. The Dark100 sensitivity to a DM annihilation signal from Ursa Major II is also compared with the sensitivities of VERITAS and CTAO-North for similar dSphs, as shown in the same figure \cite{tak22}.

\section{Conclusion}

The Dark100 array, located at Palomar Observatory, will consist of seven PANOSETI telescopes once fully operational. The sensitivity of these telescopes to very-high-energy gamma rays makes them well-suited for indirect searches for UHDM. In this work, we present a first study of the sensitivity of the complete seven-telescope array to UHDM annihilation signals from the Ursa Major II dSph. Our preliminary results indicate promising sensitivity, comparable in order of magnitude to that of VERITAS and CTAO-North, and potentially better at the highest energies. This is particularly interesting given the extended energy range accessible to Dark100 compared with current instruments.

These results should, however, be interpreted in the context of several simplifying assumptions. The IRFs are currently based on preliminary simulations, while ongoing work on instrument characterisation and calibration will allow us to refine the instrument model and improve the corresponding simulations. In addition, we neglect energy dispersion in the present analysis, effectively assuming perfect energy reconstruction. Accounting for the finite energy resolution is therefore expected to modify the predicted sensitivity. The background estimate is also based on real data collected with only three telescopes. Although this provides a useful first estimate, the improved gamma/hadron separation expected from the complete array could lead to a lower residual background and, consequently, better sensitivity \cite{rav25}.

Further improvements will include a more complete treatment of the uncertainties in the J-factor, the incorporation of energy dispersion and refined IRFs, and a more realistic background estimate. Finally, extending the analysis to a larger sample of dSphs will enable a more comprehensive comparison with existing indirect DM searches. Overall, these initial results demonstrate the potential of Dark100 to probe the UHDM parameter space at energies beyond the reach of many current gamma-ray instruments.

\section*{Acknowledgements}
The PANOSETI program is a collaborative initiative involving researchers and instrumentation teams from institutions including UC San Diego, UC Berkeley, Harvard University, Caltech, Ruhr-Universität Bochum, and the University of Delaware. It is made possible through the generous support of Franklin Antonio and the Bloomfield Family Foundation. Additional support is provided by The Planetary Society and the Bosack/Kruger Foundation (Harvard SETI), NSF grant 1407804 and the Marilyn \& Watson Alberts SETI Chair fund (UC Berkeley), the ERC Consolidator Grant No. 101124914 (Ruhr-Universität Bochum), and the General University Research Program (University of Delaware). We gratefully acknowledge the staff and programmatic support from the California Institute of Technology (Palomar Observatory).

\newpage
\printbibliography[title={References}]

\end{document}

%% file: gamma26-template.tex
\usepackage[british]{babel}
\usepackage{microtype}
\usepackage{amsmath,amsfonts,amsthm}
\usepackage[svgnames,table]{xcolor}
\definecolor{GammaDarkGreen}{rgb}{0.113,0.278,0.2745}
\definecolor{GammaCharcoal}{rgb}{0.0706, 0.0706, 0.0706}
\definecolor{GammaRed}{HTML}{B71325}
\definecolor{GammaGreen}{HTML}{004846}
\usepackage{booktabs}
\usepackage{lastpage}
\usepackage{graphicx}
\usepackage{enumitem}
\setlist{leftmargin=*,itemsep=0.4ex,parsep=0ex,topsep=0.8ex,partopsep=0ex}
\setlist[itemize]{label=\color{GammaRed}$\triangleright$}
\usepackage{sectsty}
\chapterfont{\normalfont\Large\color{GammaRed}}
\sectionfont{\normalfont\Large\color{GammaRed}}
\subsectionfont{\normalfont\large\color{GammaCharcoal}}
\subsubsectionfont{\normalfont\normalsize\color{GammaGreen}}

\usepackage{subfig}

\usepackage{caption}
\DeclareCaptionLabelFormat{abbrevfig}{\color{GammaRed}Fig.\ #2}
\DeclareCaptionLabelFormat{abbrevtab}{\color{GammaRed}Tab.\ #2}
\usepackage[pdftex]{hyperref}
\pdftrailerid{}
\hypersetup{colorlinks=true,linkcolor=GammaDarkGreen,citecolor=GammaDarkGreen,filecolor=GammaDarkGreen,urlcolor=GammaDarkGreen}

\addto\extrasenglish{%
}

\usepackage{geometry}
\usepackage[utf8]{inputenc}
\usepackage[T1]{fontenc}
\IfFileExists{nimbusmononarrow.sty}{\usepackage{nimbusmononarrow}}{}
\usepackage{tgheros}
\usepackage{sansmath}
\usepackage{fancyhdr}
\usepackage{titling}

\newcommand{\authorstyle}[1]{{\large\color{GammaCharcoal}#1}}
\newcommand{\institution}[1]{{\footnotesize\itshape\color{GammaDarkGreen}#1\/}}

\pretitle{%
    \noindent
    \begin{minipage}[t]{0.63\textwidth}\vspace{20pt}
        \LARGE\color{GammaRed}
}

\posttitle{%
    \end{minipage}%
    \hfill
    \begin{minipage}[t]{0.33\textwidth}\vspace{-50pt}
        \raggedleft
        \includegraphics[width=\linewidth]{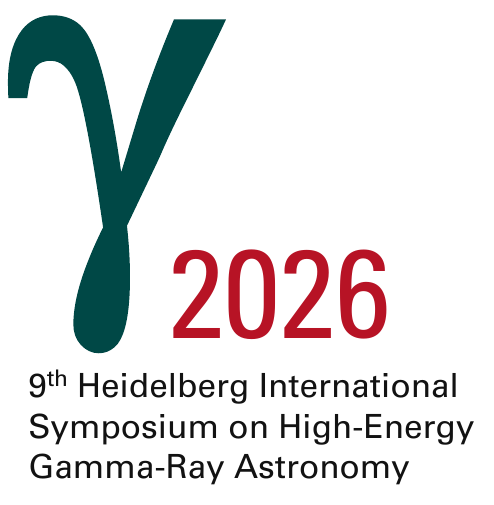}
    \end{minipage}%
}

\preauthor{\color{GammaDarkGreen}}
\postauthor{}
\predate{\begin{flushleft}\large\color{GammaRed}}
\postdate{\par\end{flushleft}}

\usepackage{lettrine}
\usepackage{xstring}
\newcommand{\initial}[1]{\lettrine[lines=2,findent=4pt,nindent=0pt]{\color{GammaRed}\emph{#1}}{}}
\newcommand{\lettrineabstract}[1]{\StrLeft{#1}{1}[\firstletter]\initial{\firstletter}\emph{{\StrGobbleLeft{#1}{1}}}}

\usepackage[backend=bibtex,style=numeric-comp,sorting=none,giveninits=true,citestyle=numeric]{biblatex}
\usepackage[autostyle=true]{csquotes}